\documentclass[aps,prc,reprint,onecolumn,11pt,amsmath,amssymb,superscriptaddress]{revtex4-2}

\usepackage{graphicx}
\usepackage{bm}
\usepackage[hidelinks,bookmarks=false]{hyperref}

\newcommand{\MeV}{\,\mathrm{MeV}}
\newcommand{\fm}{\,\mathrm{fm}}
\newcommand{\fmc}{\,\mathrm{fm}^{-3}}
\newcommand{\MeVfmc}{\,\mathrm{MeV\,fm^{3}}}
\newcommand{\MeVpfmc}{\,\mathrm{MeV\,fm^{-3}}}

\begin{document}

\title{Self-Consistent Mean-Field Approach to Strongly Interacting Pion--Antipion Matter
with Electric Interaction at Finite Temperature}

\author{V.~Karpenko}
\author{D.~Zhuravel}
\author{V.~Gnatovskyy}
\author{D.~Anchishkin}
\affiliation{Bogolyubov Institute for Theoretical Physics, Kyiv, Ukraine}

\begin{abstract}
We extend the self-consistent mean-field formalism for a system of strongly interacting bosons and
antibosons at finite temperature to a mean field that depends not only on the total particle density
but also on the net charge (isospin) density, thereby taking into account the electric interaction
between charged particles. A set of self-consistent equations for a two-component bosonic system at
a fixed charge density is obtained, including the phase with a Bose--Einstein condensate. The
formalism is applied to a gas of interacting pions and antipions. Their strong interaction is
described by a Skyrme-like mean field with attractive and repulsive terms, and the electric
interaction by a mean field linear in the charge density, whose coupling constant is estimated as
the Coulomb energy of a unit charge at the center of a uniformly charged fireball. We show that at a
fixed charge density the electric mean field only shifts the chemical potential, the pressure and
the energy density, while the densities of particles and antiparticles, the condensate density and
the critical temperature are the same as without the electric interaction. This holds for arbitrary
density dependences of the strong and electric mean fields. For the linear electric mean field the
chemical potential is shifted by $Cn_q$, and the pressure and the energy density by $Cn_q^2/2$. For
a fireball of radius $6\fm$ and the charge densities $0.05$ and $0.10\fmc$ the shift of the chemical
potential is about $16$ and $33\MeV$, respectively. The calculations are performed for temperatures
up to $160\MeV$.
\end{abstract}

\maketitle

\section{Introduction}

Pions are the lightest hadrons and by far the most abundant particles produced in relativistic
heavy-ion collisions, so their properties largely determine the thermodynamics of the hadronic
stage of the fireball. Because they are bosons, a sufficiently dense and cold pion gas may undergo
Bose--Einstein condensation (BEC), and the possible observation of this phenomenon has been
discussed for several decades. Early studies considered the formation of a pion condensate through
the decay of short-lived resonances~\cite{Ornik1993} or during the hadronization of the
quark--gluon plasma~\cite{Florkowski1996}. More recently, a thermal-model analysis of Pb+Pb
collisions at $\sqrt{s_{NN}}=2.76$~TeV indicated that about $5\%$ of all pions could originate from
a Bose--Einstein condensate~\cite{Begun2015}, which would help to explain the observed excess of
low-momentum pions. Subsequent works studied the role of finite-volume
corrections~\cite{Zalewski2017}, of the magnetic field produced in peripheral
collisions~\cite{Ayala2017}, and of pion interactions treated within the self-consistent Hartree
approximation~\cite{Kolomeitsev2021}. The Bose--Einstein condensation of interacting bosons
was studied within the thermodynamically consistent Skyrme-like mean-field model in
Refs.~\cite{Anchishkin2019JPG,Anchishkin2019UJP}, and this model was then extended to a system of bosons and antibosons
at a fixed isospin (charge) density in Refs.~\cite{Anchishkin2020JPE,Anchishkin2022PRC}.

An additional aspect of the problem is related to the conserved charges of the system. Since strong
interactions conserve the third component of isospin, one can introduce an isospin chemical
potential $\mu_I$. It has been shown that, at low isospin density, QCD at finite $\mu_I$ is
characterized by a pion condensate, which turns into a Fermi liquid with Cooper pairing at high
density~\cite{SonStephanov2001}. The phase structure at finite $\mu_I$ has been actively
investigated with effective models~\cite{Andersen2018}. At the same time, the matter created in
nucleus--nucleus collisions carries a net electric charge, mainly due to the participating protons.
The resulting Coulomb field acts differently on positively and negatively charged pions and
distorts their spectra and ratios, which can be used to infer the size of the pion source at
freeze-out~\cite{AyalaJeonKapusta1999,HADES2022}.

The net charge of the fireball is especially large in central collisions at low energies,
$\sqrt{s_{NN}}\lesssim5$~GeV, such as those studied by the HADES collaboration~\cite{HADES2022} and
planned at FAIR and NICA. In such collisions the nuclei are strongly stopped, and a compact fireball
is formed, whose size is close to the size of the colliding nuclei, $R\approx6$--$7\fm$. Its net
charge density is of the order of the charge density of nuclear matter, $0.06$--$0.08\,e\fmc$, and
it can be even larger at the stage of maximal compression. The Coulomb energy of a charged pion in
such a fireball reaches tens of MeV, i.e., it is of the same order as the strong mean field.

Motivated by this, we consider a homogeneous
system of charged pions and antipions in a region of the fireball size at a fixed net charge
density, which is treated as an external parameter, and we do not try to describe a particular
experiment. We restrict ourselves to temperatures $T\le160\MeV$, i.e., below the
deconfinement transition, where the description in terms of pion degrees of freedom is reasonable.

Thus, a consistent description of a hot pion--antipion system has to take into account both
the strong (density-dependent) interaction and the electric interaction, the latter depending on
the net charge density rather than on the total density. The present study is an extension of the
model of Ref.~\cite{Anchishkin2022PRC}: for a two-component system of oppositely charged bosons we
consider a mean field that depends on both the total density and the net charge density, and apply
this approach to an interacting pion--antipion gas. Besides the chemical potential and the
pressure, we calculate the heat capacity and the isothermal bulk modulus; the latter characterizes
the stiffness of the equation of state and the mechanical stability of the homogeneous system.

The paper is organized as
follows. In Sec.~\ref{sec:formalism} the general formalism is derived, including the phase with the
condensate. Section~\ref{sec:model} describes the model system and the estimate of the electric
interaction constant. In Sec.~\ref{sec:results} the results of the numerical calculations are
presented for the densities of pions and antipions, the condensate, the chemical potential, the
pressure, the heat capacity and the isothermal bulk modulus, and the conclusions are given in Sec.~\ref{sec:conclusions}.

\section{General formalism of the mean-field approach}
\label{sec:formalism}

For a two-component system of strongly interacting particles and antiparticles at finite temperature, with the
electric interaction between the charged particles taken into account, the free energy density can
be written as
\begin{equation}
\Phi = \Phi_1^{(0)}(n_1) + \Phi_2^{(0)}(n_2) + \Phi_n(n) + \Phi_q(n_q).
\label{eq:Phi}
\end{equation}
In the above relation, $\Phi_{1,2}^{(0)}$ are the components of the free energy that do not
depend on the interaction, i.e., the free energy densities of the ideal gases of particles of the
first and second kind. $\Phi_n(n)$ is the component of the free energy that depends on the
particle density irrespective of the particle type; it is related to the strong (nuclear)
interaction. A two-component system with only this type of interaction was studied in
Ref.~\cite{Anchishkin2022PRC}. Here we add the term $\Phi_q(n_q)$, which is related to the presence
of electric charge in the system. For a two-component system of oppositely charged particles, the total
density and the net charge density are $n=n_1+n_2$ and $n_q=n_1-n_2$. In what follows, the
particles of the first kind are $\pi^-$ and those of the second kind are $\pi^+$, so that $n_q$ is
the net charge density in units of $-e$. Since $\Phi_q$ is an even function of $n_q$ (see
Sec.~\ref{sec:model}), this choice of sign does not matter.

Using the relations
\begin{equation}
\mu_i = \left(\frac{\partial \Phi}{\partial n_i}\right)_{T,\,n_{j\neq i}} ,
\end{equation}
we obtain the chemical potentials of the particles of the first and second kind:
\begin{align}
\mu_1 &= \frac{\partial \Phi_1^{(0)}}{\partial n_1} + \frac{\partial \Phi_n}{\partial n}
        + \frac{\partial \Phi_q}{\partial n_q}, \\
\mu_2 &= \frac{\partial \Phi_2^{(0)}}{\partial n_2} + \frac{\partial \Phi_n}{\partial n}
        - \frac{\partial \Phi_q}{\partial n_q}.
\end{align}
Let us introduce the notation
\begin{align}
U_n(n) &= \frac{\partial \Phi_n}{\partial n}(n), \\
U_q(n_q) &= \frac{\partial \Phi_q}{\partial n_q}(n_q),
\end{align}
and obtain
\begin{align}
\mu_1 &= \mu_1^{(0)} + U_n(n) + U_q(n_q), \label{eq:mu1}\\
\mu_2 &= \mu_2^{(0)} + U_n(n) - U_q(n_q). \label{eq:mu2}
\end{align}
Here $\mu_1^{(0)}$ and $\mu_2^{(0)}$ are the chemical potentials of the ideal gas of particles of
the 1st and 2nd kind.

We use the expression
\begin{equation}
p = \mu_1 n_1 + \mu_2 n_2 - \Phi
\end{equation}
and obtain
\begin{align}
p(n_1,n_2,T) ={}& \left(\mu_1^{(0)} n_1 - \Phi_1^{(0)}\right) + \left(\mu_2^{(0)} n_2 - \Phi_2^{(0)}\right)
 \nonumber\\
 &+ \left(U_n n - \Phi_n\right) + \left(U_q n_q - \Phi_q\right).
\end{align}
Introducing the notation for the pressures of the free gases
\begin{equation}
p_1^{(0)} = \mu_1^{(0)} n_1 - \Phi_1^{(0)}, \qquad p_2^{(0)} = \mu_2^{(0)} n_2 - \Phi_2^{(0)},
\end{equation}
and the notation for the excess pressure of the strong interaction and of the electric interaction,
$p_n^{ex}=U_n n-\Phi_n$ and $p_q^{ex}=U_q n_q-\Phi_q$, we obtain
\begin{equation}
p(n_1,n_2,T) = p_1^{(0)} + p_2^{(0)} + p_n^{ex} + p_q^{ex}.
\end{equation}

We use the expression for the pressure of the one-component ideal gas
\begin{align}
p_i^{(0)} &= \mu_i^{(0)} n_i - \Phi_i^{(0)} \nonumber\\
 &= \frac{g}{3}\int\frac{d^3k}{(2\pi)^3}\,\frac{\bm{k}^2}{\omega_k}\,
  f\!\left(\omega_k;\mu_i^{(0)}\right), \qquad i=1,2,
\end{align}
where
\begin{equation}
f\!\left(\omega_k;\mu^{(0)}\right) = \left\{\exp\!\left[\frac{\omega_k-\mu^{(0)}}{T}\right]-1\right\}^{-1},
\end{equation}
and $\omega_k = \sqrt{m^2+\bm{k}^2}$.

We express $\mu_1^{(0)}$ and $\mu_2^{(0)}$ from the equations for the chemical potentials
\eqref{eq:mu1}--\eqref{eq:mu2} and obtain
\begin{align}
\mu_1^{(0)} &= \mu_1 - U_n(n) - U_q(n_q),\\
\mu_2^{(0)} &= \mu_2 - U_n(n) + U_q(n_q).
\end{align}
Thus, the expression for the total pressure of the interacting system $p$ can be rewritten as
\begin{align}
p(T,n_1,n_2) ={}& \frac{g}{3}\int\frac{d^3k}{(2\pi)^3}\,\frac{\bm{k}^2}{\omega_k}
 \Big[f\!\left(E^{+};\mu_1\right) + f\!\left(E^{-};\mu_2\right)\Big] \nonumber\\
&+ p_n^{ex}(n) + p_q^{ex}(n_q),
\label{eq:p}
\end{align}
where $g$ is the degeneracy factor ($g=1$ for $\pi^-$ and $\pi^+$) and
\begin{equation}
E^{\pm}(\bm{k},n,n_q) = \sqrt{m^2+\bm{k}^2} + U_n(n) \pm U_q(n_q)
\label{eq:E}
\end{equation}
is the effective energy of a single particle.

In order to obtain a self-consistent equation for the total particle number density $n$, it is
convenient to pass from the variables $(T,n_1,n_2)$ to the variables $(T,\mu_1,\mu_2)$. In this
case the total particle density $n$ in the system is also a function of the new variables
$(T,\mu_1,\mu_2)$. Note that it is the presence of the excess pressures $p_n^{ex}$ and
$p_q^{ex}$ in Eq.~\eqref{eq:p} that makes the approach thermodynamically consistent: when the
derivatives of $p$ with respect to $\mu_i$ are calculated, the terms related to the dependence of
$U_n$ and $U_q$ on the densities cancel, and one obtains
$n_i=(\partial p/\partial\mu_i)_T$~\cite{Anchishkin2019JPG,Anchishkin2022PRC}. Then for the total
particle density we obtain
\begin{align}
n = n_1 + n_2 &= \left(\frac{\partial p}{\partial \mu_1}\right)_T + \left(\frac{\partial p}{\partial \mu_2}\right)_T
\nonumber\\
&= g\int\frac{d^3k}{(2\pi)^3}\Big[f\!\left(E^{+};\mu_1\right) + f\!\left(E^{-};\mu_2\right)\Big].
\end{align}
As in Ref.~\cite{Anchishkin2022PRC}, we assume that at a fixed temperature the particles and
antiparticles are in equilibrium with respect to the processes of pair creation and annihilation.
Then, due to the opposite sign of the charge, the chemical potentials of the particles and
antiparticles have opposite signs,
\begin{equation}
\mu_1 = -\mu_2 \equiv \mu .
\end{equation}
Fixing the net charge density $n_q$, we obtain the system of self-consistent equations for
strongly interacting bosons and antibosons with the electric interaction taken into
account~\cite{Anchishkin2022PRC}:
\begin{align}
n &= g\int\frac{d^3k}{(2\pi)^3}\Big[f\!\left(E^{+};\mu\right)
 + f\!\left(E^{-};-\mu\right)\Big],\nonumber\\
n_q &= g\int\frac{d^3k}{(2\pi)^3}\Big[f\!\left(E^{+};\mu\right)
 - f\!\left(E^{-};-\mu\right)\Big],
\label{eq:system}
\end{align}
where the effective energies $E^\pm$ are given by Eq.~\eqref{eq:E}. Here $U_n(n)$ is the mean
field that takes into account the interaction between bosons. This field depends only on the total
density of bosons $n=n_1+n_2$ and reflects the presence in the system of other strongly interacting
particles (for example, $\rho$-mesons and nucleon--antinucleon pairs). The field $U_q(n_q)$ takes
into account the electric interaction in the two-component system of charged particles. Here
$n_q=n_1-n_2$ is the net charge density, i.e., the difference between the number densities of
particles and antiparticles.

\subsection{Bose--Einstein condensate phase}
\label{sec:bec}

The Bose distribution function of the particles of the first kind requires that
$\mu\le E^+(\bm 0,n,n_q)=m+U_n(n)+U_q(n_q)$. When the temperature decreases at a fixed $n_q>0$, the
chemical potential reaches this value at the critical temperature $T_c$, and for $T<T_c$ it remains
equal to it:
\begin{equation}
\mu = m + U_n(n) + U_q(n_q).
\label{eq:mu_cond}
\end{equation}
If we substitute Eq.~\eqref{eq:mu_cond} into the distribution functions, we see that the thermal
particles of the first kind are distributed as an ideal gas with the chemical potential equal to
the mass, $f(E^+;\mu)=f(\omega_k;m)$. Therefore, their density cannot be larger than
\begin{equation}
n_\mathrm{lim}(T) = g\int\frac{d^3k}{(2\pi)^3}\,
\left\{\exp\!\left[\frac{\omega_k-m}{T}\right]-1\right\}^{-1},
\label{eq:nlim}
\end{equation}
which does not depend on the mean field~\cite{Anchishkin2022PRC}. The remaining particles occupy the
state with $\bm k=0$ and form the condensate, $n_1=n_\mathrm{cond}+n_\mathrm{lim}(T)$. The
antiparticles stay in the thermal phase, and their density is
\begin{equation}
n_2 = g\int\frac{d^3k}{(2\pi)^3}\,
\left\{\exp\!\left[\frac{\omega_k+m+2U_n(n)}{T}\right]-1\right\}^{-1}.
\label{eq:n2_cond}
\end{equation}
Together with the relation $n=n_q+2n_2$, Eq.~\eqref{eq:n2_cond} is a self-consistent equation for $n$
at given $T$ and $n_q$. As was shown in Ref.~\cite{Anchishkin2022PRC}, only the component with the
higher density, here $\pi^-$, forms the condensate. The condensate disappears at the critical
temperature, which is determined by the condition $n_q+n_2(T_c)=n_\mathrm{lim}(T_c)$. Hence, the
curve $n_\mathrm{lim}(T)$ is the boundary of the region where the condensate exists. The condensed
particles do not contribute to the thermal part of the pressure~\eqref{eq:p}, but they enter the
excess pressures through $n$ and $n_q$. Note also that $U_q$ enters neither Eq.~\eqref{eq:nlim} nor
Eq.~\eqref{eq:n2_cond}.

\subsection{Electric mean field at a fixed charge density}
\label{sec:shift}

When $n_q$ is fixed, the electric mean field $U_q(n_q)$ is a constant. The distribution
functions in Eq.~\eqref{eq:system} depend only on the combinations $E^+-\mu$ and $E^-+\mu$, so this
constant can be included into the redefined chemical potential $\mu'=\mu-U_q(n_q)$:
\begin{equation}
E^+-\mu = \omega_k+U_n(n)-\mu', \qquad E^-+\mu = \omega_k+U_n(n)+\mu'.
\end{equation}
With $\mu'$ instead of $\mu$, Eqs.~\eqref{eq:system} and \eqref{eq:mu_cond} take the same form as
for the system without the electric interaction. Therefore, at a given $n_q$ the densities $n_1$,
$n_2$, $n_\mathrm{cond}$ and the critical temperature $T_c$ are exactly the same as for $U_q=0$,
while the chemical potential is shifted by a constant, $\mu(T)=\mu_0(T)+U_q(n_q)$, where $\mu_0$ is
the chemical potential at $U_q=0$. In the same way, the pressure and the free energy density are
shifted by the constants $p_q^{ex}(n_q)$ and $\Phi_q(n_q)$, and the energy density
$\varepsilon=\Phi+Ts$ is shifted by $\Phi_q(n_q)$, whereas the entropy density and the heat capacity
do not change. Thus, at a fixed charge density the electric interaction does not affect the
densities of particles, but it shows up in the chemical potential, the pressure and the energy
density.

\section{Model system: interacting pion--antipion gas}
\label{sec:model}

For the numerical calculations, a system of interacting pions and antipions was considered.
The mass of the particles was chosen equal to the rest mass of the $\pi^{+}$ and $\pi^{-}$ mesons,
namely $m=139$~MeV. The mean field $U_n(n)$ was chosen in the form of a Skyrme-like
potential~\cite{Anchishkin2019JPG,Anchishkin2022PRC}
\begin{equation}
U_n(n) = -A\,n + B\,n^2,
\label{eq:Skyrme}
\end{equation}
where $A$ and $B$ are the attraction and repulsion parameters, respectively, which have to be
specified. This field has two terms of different signs, which makes it possible to take into
account both repulsion and attraction in the system. The presence of such a field can be
interpreted as an effective description of the strong interaction. The repulsion term contains the
particle density in a higher power in order to avoid the collapse of the system at high densities.

For the repulsion coefficient $B$ a fixed value was used, obtained from an estimate based on the
virial expansion~\cite{Anchishkin2022PRC}, $B=10\,m\,v_0^2$ with $v_0$ equal to
four times the proper volume of a particle, i.e.\ $v_0 = 16\pi r_0^3/3$. In these numerical
calculations $v_0 = 0.45~\mathrm{fm}^3$, which corresponds to a ``particle radius''
$r_0\approx 0.3$~fm. In this case the repulsion coefficient equals $B/m = 2.025~\mathrm{fm}^6$, and
it remains constant in all the calculations presented. The attraction coefficient $A$ was
parametrized through the dimensionless parameter
\begin{equation}
\kappa \equiv \frac{A}{2\sqrt{mB}} .
\end{equation}
The value $\kappa=1$, i.e., $A=A_c=2\sqrt{mB}$, corresponds to the case when the two roots of
the equation $m+U_n(n)=0$ coincide. For $\kappa<1$ this equation has no real roots, and the energy
of a particle at rest, $m+U_n(n)$, is positive at all densities~\cite{Anchishkin2022PRC}.
In the present work we use $\kappa=0.3$, which corresponds to a weak attraction.

The field $U_q(n_q)$, which takes into account the electric interaction, was chosen in the
following form
\begin{equation}
U_q(n_q) = C\,n_q .
\label{eq:Uq}
\end{equation}
This is the simplest choice that agrees with the symmetry of the system with respect to the
change of the signs of all charges. The free energy density must be an even function of $n_q$,
while the field $U_q$ must be odd: when the charge of the medium changes its sign, the potential
energy of a given particle related to the electric interaction also changes its sign. The
corresponding free energy density and excess pressure are $\Phi_q=p_q^{ex}=Cn_q^2/2$.

The electric interaction constant $C$ was estimated from the energy of the interaction of a
point charge with the charge distributed over the medium. For a particle with the unit charge
placed in a medium with the uniform charge density $e\,n_q$ this energy is
\begin{equation}
U_q = e^2 n_q \int_V \frac{dV}{r} ,
\end{equation}
where $e^2\approx1.44\MeV\fm$ is the squared elementary charge in Gaussian units
($e^2\approx1/137$ for $\hbar=c=1$). For an infinite medium this integral diverges, but in
nucleus--nucleus collisions we always deal with a system of finite size. Therefore, we take a
sphere of radius $R$ of the fireball size with the particle at its center. Then
$\int_V dV/r=2\pi R^2$, and comparison with Eq.~\eqref{eq:Uq} gives
\begin{equation}
C = 2\pi e^2 R^2 .
\label{eq:C}
\end{equation}
For $R=6\fm$, which corresponds to a compact fireball in a central collision of heavy nuclei at low
energy, we obtain $C\approx326\MeVfmc$. For the charge densities $n_q=0.05$ and $0.10\fmc$
considered below, the electric mean field is $U_q\approx16$ and $33\MeV$, respectively. In the
present model the electric field is created by the net charge of the pions themselves. The field of
other charged particles, mainly protons, can be included by adding their charge density to $n_q$ in
Eq.~\eqref{eq:Uq}.

\section{Numerical results}
\label{sec:results}

The self-consistent equations of Sec.~\ref{sec:formalism} were solved numerically for
$\kappa=0.3$ and two values of the net charge density, $n_q=0.05$ and $0.10\fmc$, in the
temperature interval $0\le T\le160\MeV$. The calculations were carried out without the electric
interaction, $C=0$, and with $C\approx326\MeVfmc$, which corresponds to $R=6\fm$.

\subsection{Particle densities and the condensate}
\label{sec:res_densities}

\begin{figure}[!htbp]
\centering
\includegraphics[width=0.49\linewidth]{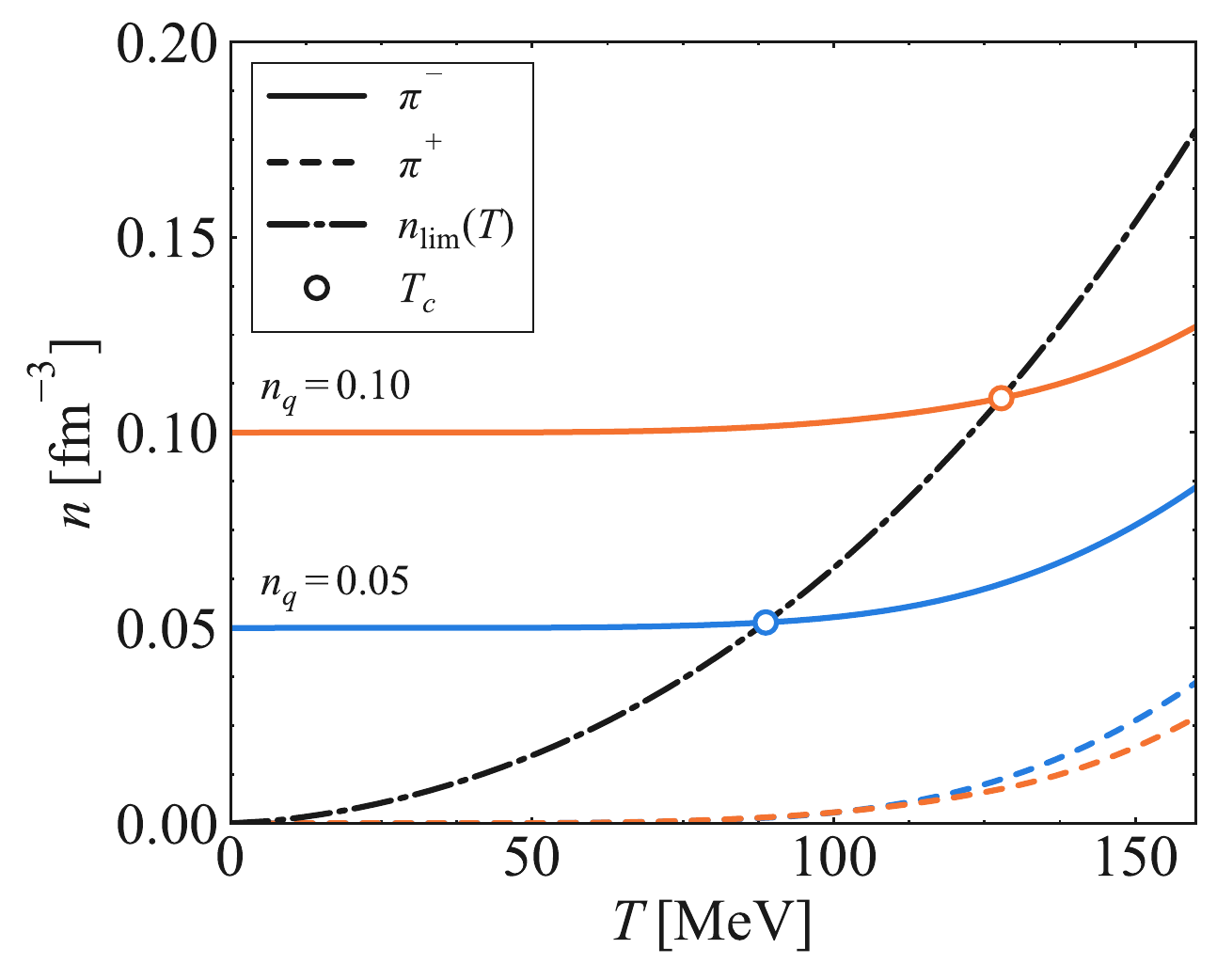}\hfill
\includegraphics[width=0.49\linewidth]{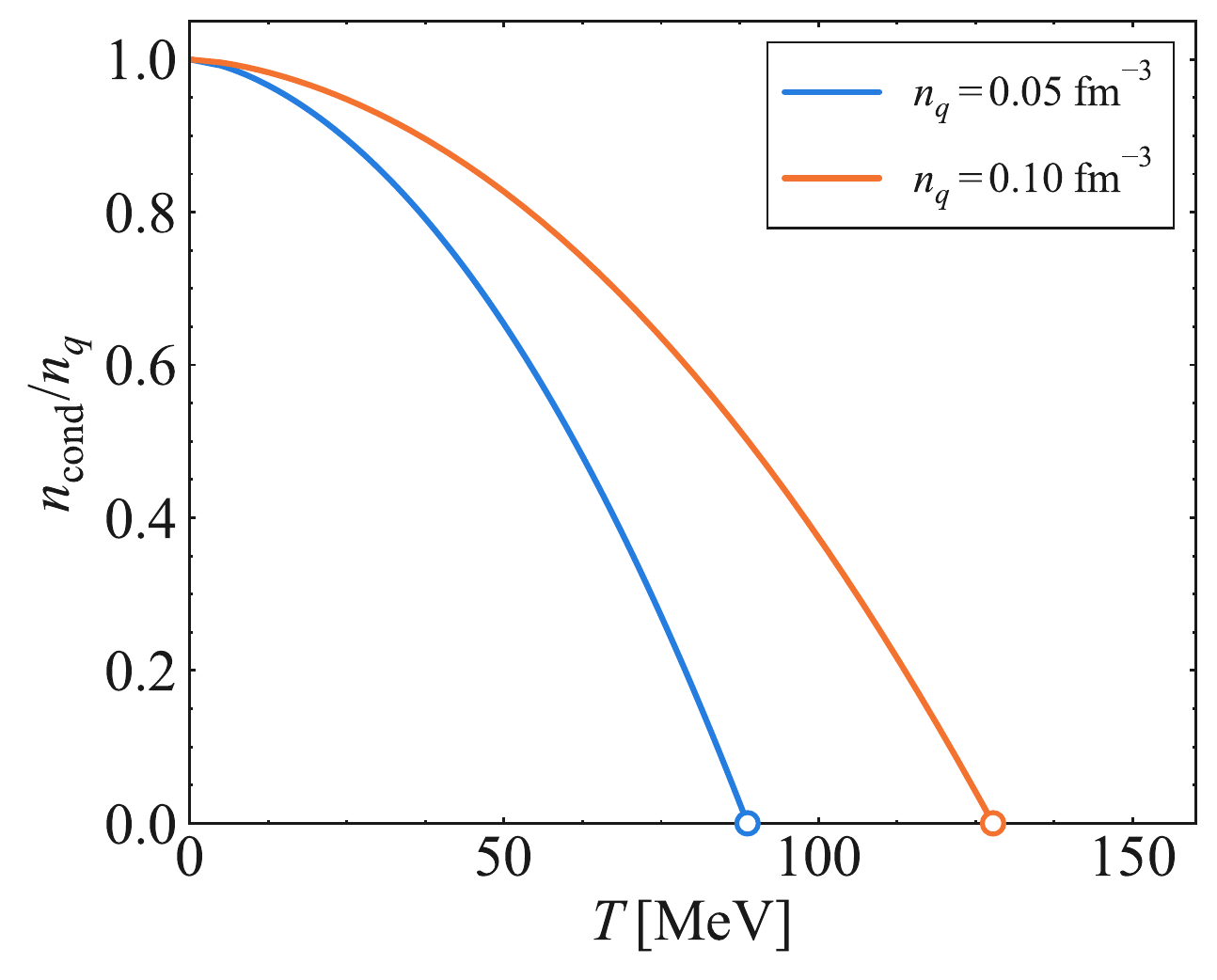}
\caption{The densities of $\pi^-$ mesons (solid curves) and $\pi^+$ mesons (dashed curves)
versus temperature (left panel) for $\kappa=0.3$ and the net charge densities $n_q=0.05$ and
$0.10\fmc$. At a fixed $n_q$ the densities do not depend on the electric interaction constant $C$.
The dash-dotted curve is the maximal density of thermal $\pi^-$ mesons, $n_\mathrm{lim}(T)$,
Eq.~\eqref{eq:nlim}. The right panel shows the fraction of $\pi^-$ mesons in the condensate,
$n_\mathrm{cond}/n_q$. The open circles mark the critical temperatures $T_c$; below $T_c$ the
$\pi^-$ mesons form the Bose--Einstein condensate.}
\label{fig:density}
\end{figure}

The densities of $\pi^-$ and $\pi^+$ mesons are depicted in the left panel of Fig.~\ref{fig:density}. As follows
from Sec.~\ref{sec:shift}, they do not depend on $C$. One can see that at low temperatures the
density of $\pi^-$ mesons is close to $n_q$, while the density of $\pi^+$ mesons is very small up to
$T\approx100\MeV$. The dash-dotted curve in Fig.~\ref{fig:density} is the maximal density of thermal
$\pi^-$ mesons, $n_\mathrm{lim}(T)$, Eq.~\eqref{eq:nlim}. The curves of the $\pi^-$ density cross it
at the critical temperatures $T_c\approx88.7$ and $127.8\MeV$ for $n_q=0.05$ and $0.10\fmc$,
respectively. Below $T_c$ the $\pi^-$ mesons form the Bose--Einstein condensate. The fraction of
particles in the condensate, $n_\mathrm{cond}/n_q$, is shown in the right panel of Fig.~\ref{fig:density}. At
$T=50\MeV$ it is equal to $0.65$ and $0.83$, and it goes to zero at $T=T_c$.

\subsection{Chemical potential and pressure}
\label{sec:res_mu_p}

\begin{figure}[!htbp]
\centering
\includegraphics[width=0.65\linewidth]{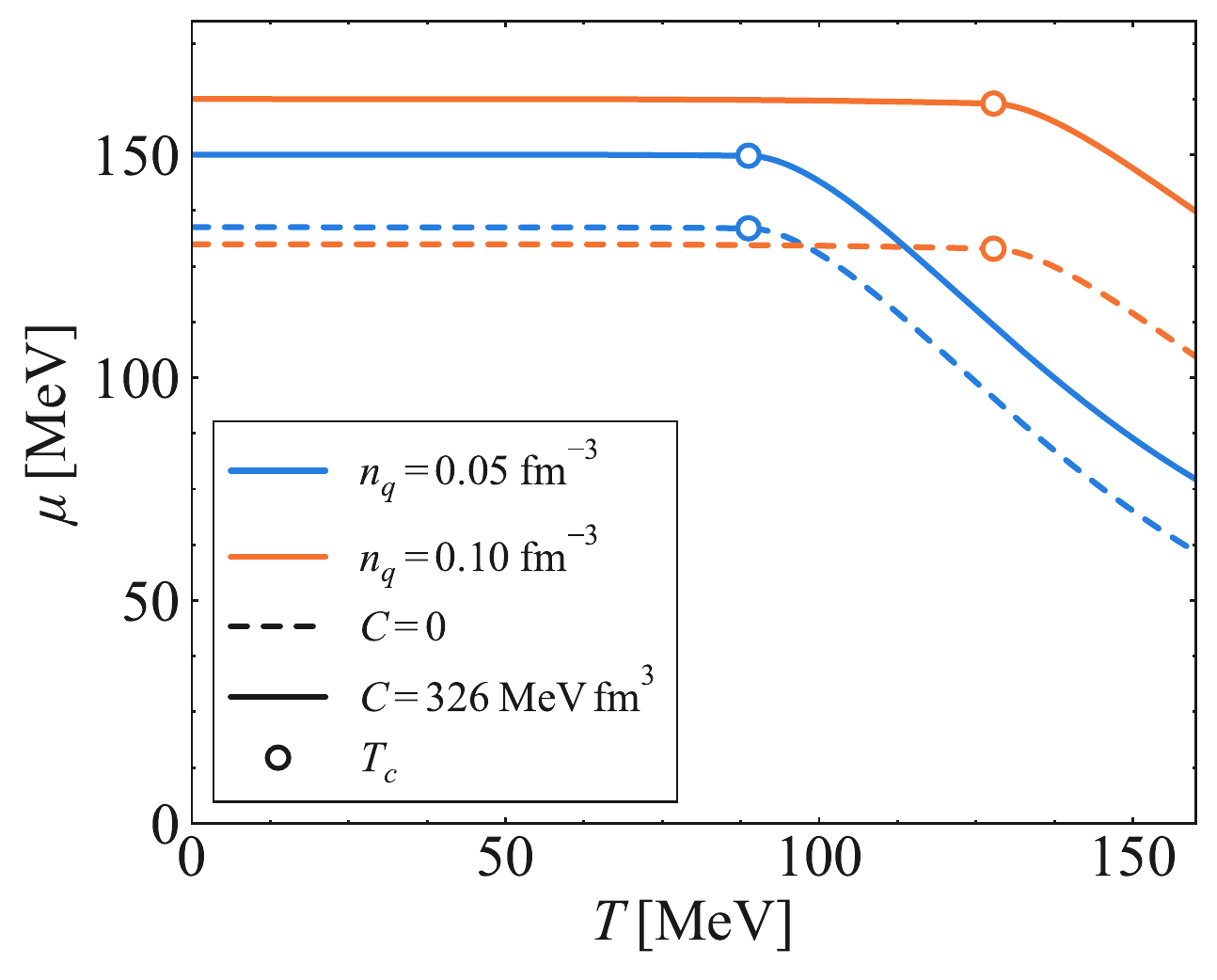}
\caption{The chemical potential versus temperature for $\kappa=0.3$ and $n_q=0.05$ and
$0.10\fmc$ without the electric interaction ($C=0$, dashed curves) and with
$C=2\pi e^2 R^2\approx326\MeVfmc$, $R=6\fm$ (solid curves). The curves of the same color
differ by the constant $Cn_q$. The open circles mark the critical temperatures $T_c$.}
\label{fig:mu}
\end{figure}

The chemical potential is shown in Fig.~\ref{fig:mu}. In the phase with the condensate $\mu$
is almost constant and is given by Eq.~\eqref{eq:mu_cond}; above $T_c$ it decreases with
temperature. The curves obtained with and without the electric interaction differ by the constant
$U_q=Cn_q\approx16$ and $33\MeV$, in agreement with Sec.~\ref{sec:shift}. Note that at $T=0$ this
shift is larger than the strong mean field, $|U_n(n_q)|\approx5$ and $9\MeV$.

\begin{figure}[!htbp]
\centering
\includegraphics[width=0.49\linewidth]{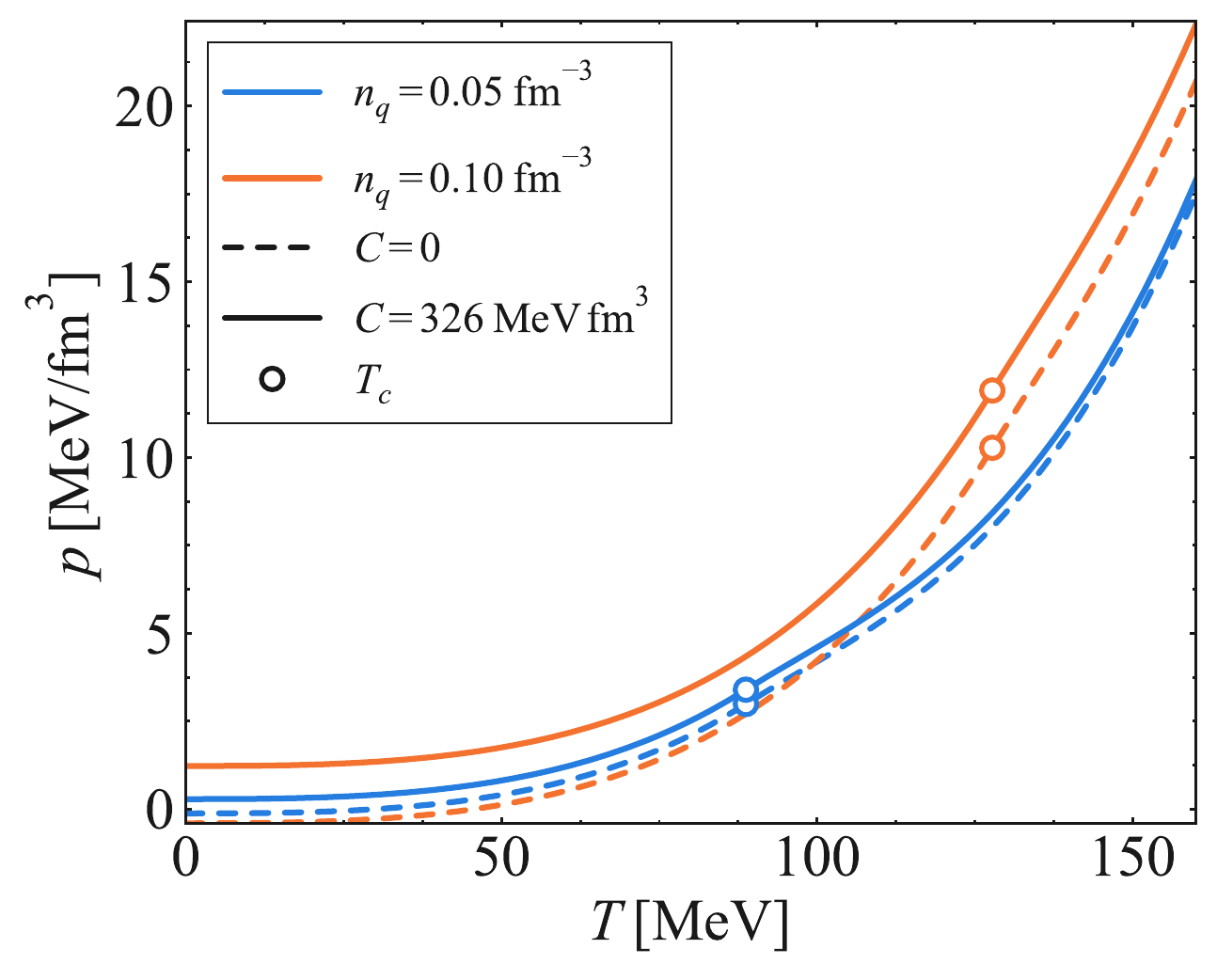}\hfill
\includegraphics[width=0.49\linewidth]{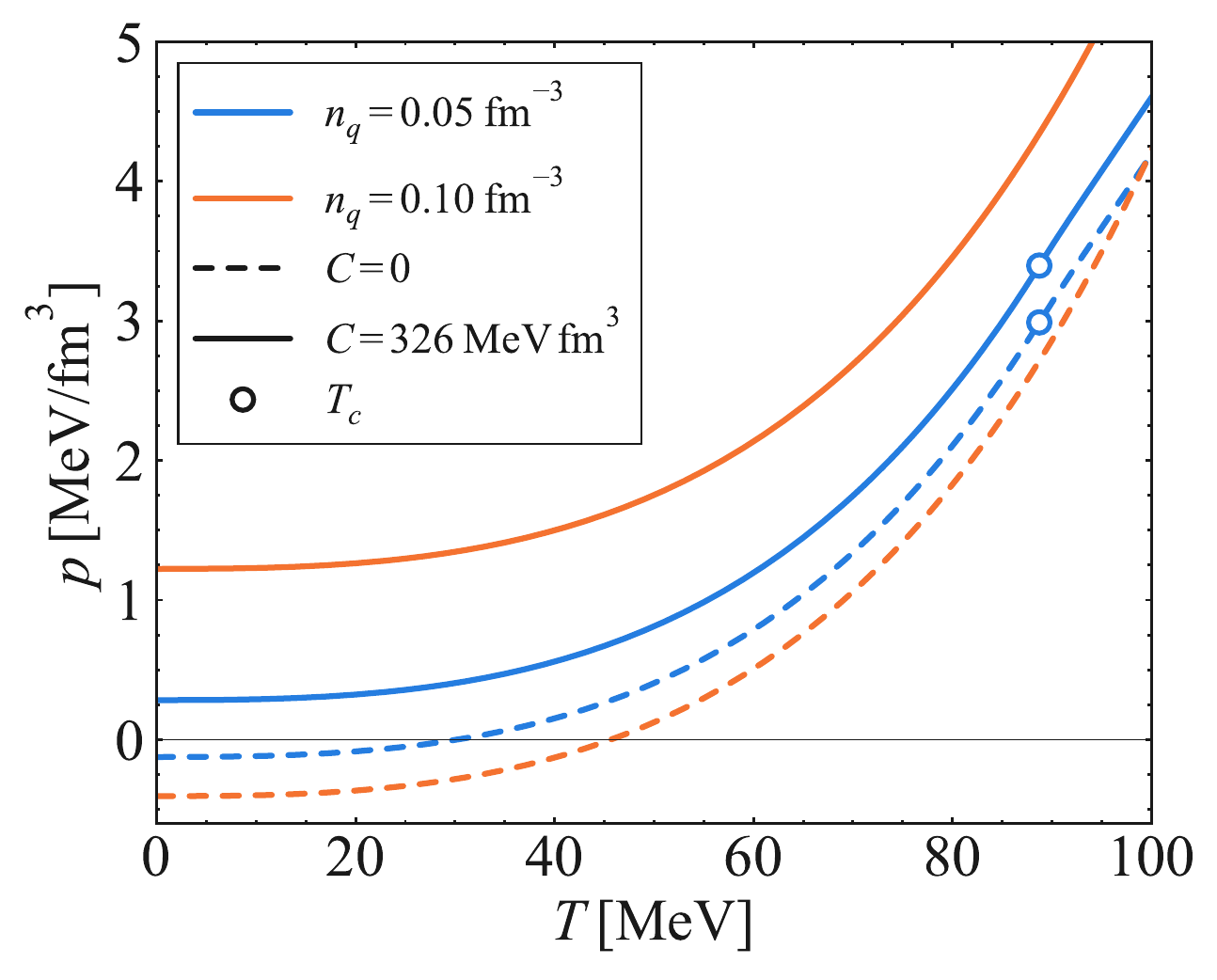}
\caption{The pressure versus temperature for the same parameters as in Fig.~\ref{fig:mu}
in the whole temperature interval (left) and in the region of low temperatures (right). The
curves of the same color differ by the constant $Cn_q^2/2$. The open circles mark the
critical temperatures $T_c$.}
\label{fig:pressure}
\end{figure}

The pressure is shown in Fig.~\ref{fig:pressure}. The electric interaction adds the constant
excess pressure $p_q^{ex}=Cn_q^2/2\approx0.41$ and $1.63\MeVpfmc$. At high temperatures this is a
small correction, since the pressure reaches $17$--$22\MeVpfmc$ at $T=160\MeV$. At low temperatures,
however, the electric contribution to the pressure is the main one (see
the right panel of Fig.~\ref{fig:pressure}).
Note that without the electric interaction the pressure curves for both considered values of
charge densities (blue and orange dashed curves) cross at $T\approx99\MeV$. At lower temperatures the pressure of the system with
$n_q=0.10\fmc$ is smaller: the additional charge goes into the condensate, which gives no thermal
pressure but increases the absolute value of the negative excess pressure $p_n^{ex}(n)$ caused by
the attraction, while above $T_c$ for $n_q=0.05\fmc$ the thermal pressure of the denser system grows
faster. With the electric interaction (solid blue and orange) the curves do not cross, because the difference of the
electric terms $Cn_q^2/2$ for the two densities, $\approx1.22\MeVpfmc$, exceeds the low-temperature
difference $\approx0.28\MeVpfmc$ caused by the strong mean field.

Model without the electric interaction  considered in~\cite{Anchishkin2020JPE,Anchishkin2022PRC} suffers from the problem -- the pressure is negative at low
temperatures, $T\lesssim30$ and $46\MeV$ for $n_q=0.05$ and $0.10\fmc$, respectively. This was the case because of the
attraction in the strong mean field, while with the electric interaction the pressure is positive in the whole
temperature interval, i.e. negative $p_n^{ex}$ is compensated by positive $p_q^{ex}$. In this sense, consideration of the electric interaction improves the model and eliminates the problem of negative pressure.

\subsection{Heat capacity and bulk modulus}
\label{sec:res_cv_K}

\begin{figure}[!htbp]
\centering
\includegraphics[width=0.65\linewidth]{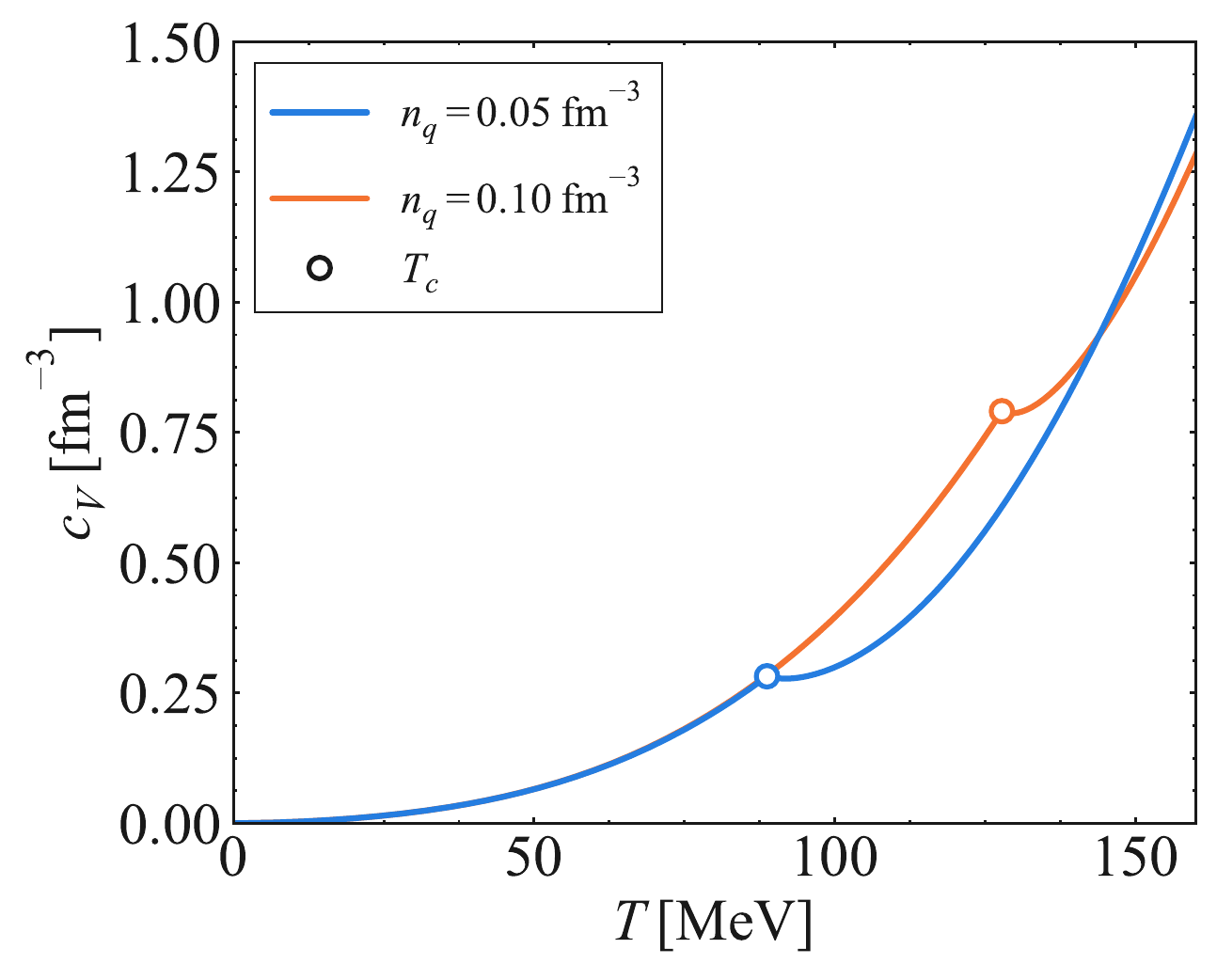}
\caption{The heat capacity $c_V$ versus temperature for $\kappa=0.3$ and $n_q=0.05$ and
$0.10\fmc$. At a fixed $n_q$ it does not depend on the electric interaction constant $C$. The open
circles mark the critical temperatures $T_c$.}
\label{fig:heat_capacity}
\end{figure}

The heat capacity at a fixed charge density,
\begin{equation}
c_V = T\left(\frac{\partial s}{\partial T}\right)_{n_q}
    = -T\left(\frac{\partial^2\Phi}{\partial T^2}\right)_{n_q},
\label{eq:cV}
\end{equation}
is shown in Fig.~\ref{fig:heat_capacity}. According to Sec.~\ref{sec:shift}, it does not depend on
$C$. In the phase with the condensate the heat capacities for the two charge densities are almost
the same: below the lower critical temperature, $T_c\approx88.7\MeV$, they differ by less
than $1\%$. The reason is that the thermal
$\pi^-$ mesons have the density $n_\mathrm{lim}(T)$, Eq.~\eqref{eq:nlim}, which does not depend on
$n_q$, while the density of $\pi^+$ mesons remains low. At $T_c$ the heat capacity is continuous,
but its slope changes abruptly: below $T_c$ the heat capacity increases with temperature, while
just above $T_c$ it slightly decreases, as for the ideal Bose gas, and then increases again.

\begin{figure}[!htbp]
\centering
\includegraphics[width=0.65\linewidth]{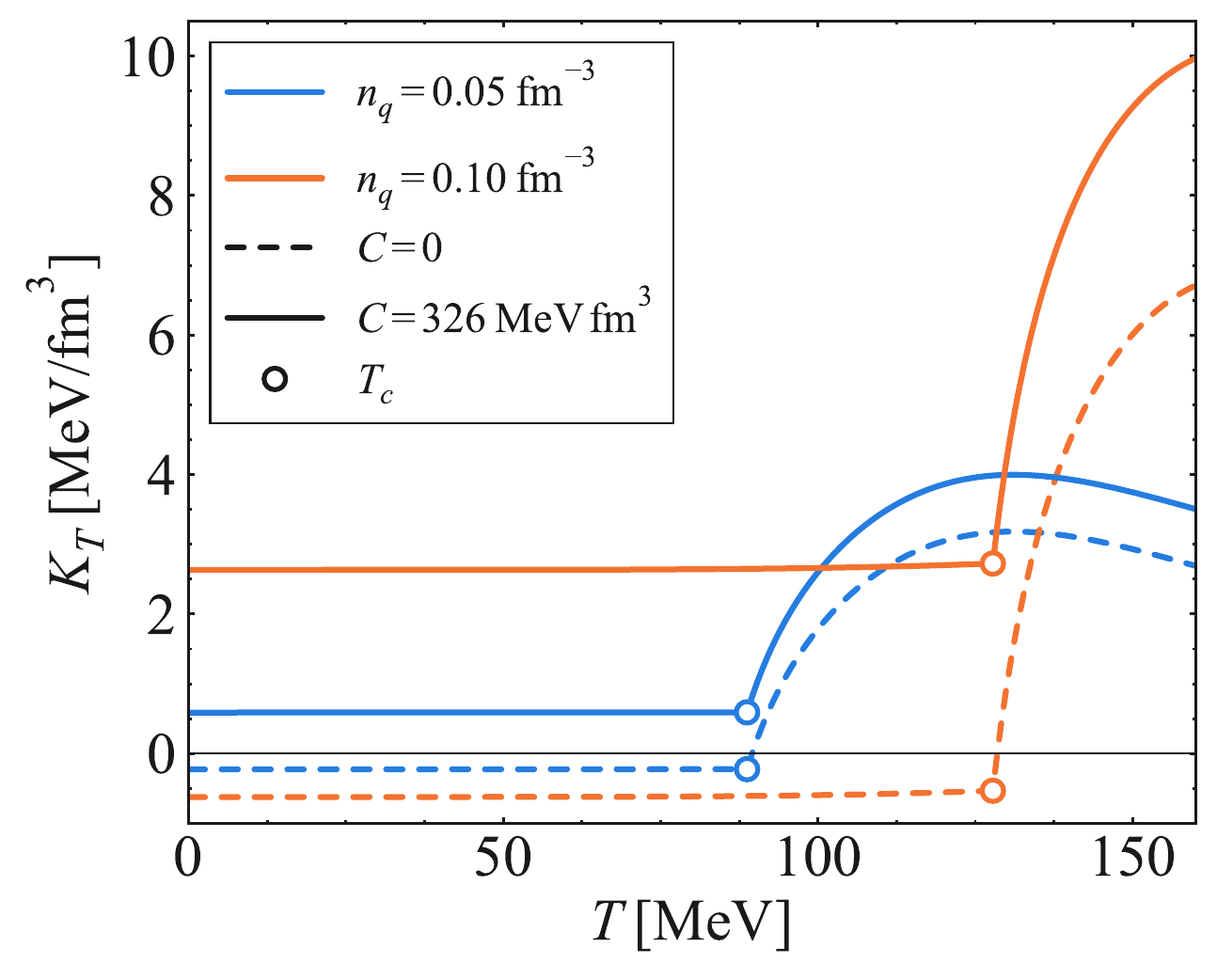}
\caption{The isothermal bulk modulus $K_T$ versus temperature for the same parameters as in
Fig.~\ref{fig:mu}. The curves of the same color differ by the constant $Cn_q^2$. The open circles
mark the critical temperatures $T_c$.}
\label{fig:bulk_modulus}
\end{figure}

The response of the system to compression is characterized by the isothermal bulk modulus
\begin{equation}
K_T = -V\left(\frac{\partial p}{\partial V}\right)_{T,N_q}
    = n_q^2\left(\frac{\partial\mu}{\partial n_q}\right)_T ,
\label{eq:KT}
\end{equation}
where $N_q=n_qV$ is the net charge of the system, which does not change upon compression. The
second equality follows from the Gibbs--Duhem relation $dp=s\,dT+n_q\,d\mu$. We calculate the
derivative $\partial\mu/\partial n_q$ analytically from the self-consistent equations. The result
is shown in Fig.~\ref{fig:bulk_modulus}. Since at a fixed $n_q$ the chemical potential is shifted by
$Cn_q$ (Sec.~\ref{sec:shift}), the electric interaction adds the constant $Cn_q^2\approx0.81$ and
$3.26\MeVpfmc$ to $K_T$.

In the condensed phase $K_T$ is almost independent of temperature: on the scale of the figure
the curves are nearly horizontal and rise only slightly towards $T_c$. Their level is the $T=0$
value
\begin{equation}
K_T(T=0) = n_q^2\left(C-A+2Bn_q\right),
\label{eq:KT0}
\end{equation}
and the weak rise is due to thermal $\pi^+$ mesons, whose density remains low in this phase.
Without the electric interaction $K_T$ is negative in the condensed phase, $K_T(T=0)\approx-0.23$
and $-0.62\MeVpfmc$ for $n_q=0.05$ and $0.10\fmc$, respectively, which means that the homogeneous
system is mechanically unstable because of the attraction in the strong mean field. It changes sign
slightly above $T_c$, at $T\approx89.5$ and $128.5\MeV$. With the electric interaction $K_T$ is
positive in the whole temperature interval, since $C>A$. At $T_c$ the bulk modulus is continuous,
but its slope changes abruptly, and above $T_c$ it grows rapidly with temperature; for
$n_q=0.05\fmc$ it reaches a maximum at $T\approx131\MeV$.

\section{Conclusions}
\label{sec:conclusions}

In this paper, we have extended the thermodynamically consistent mean-field
approach~\cite{Anchishkin2019JPG,Anchishkin2022PRC} to a system of bosons
and antibosons in which the mean field depends both on the total particle density and on the net
charge density. As a model study motivated by central nucleus--nucleus collisions at low energies,
the approach was applied to a gas of charged pions and antipions with a Skyrme-like strong mean
field and an electric mean field linear in the charge density.

It was shown that at a fixed charge density the electric mean field enters the
self-consistent equations only through a shift of the chemical potential. Therefore, the densities
of pions and antipions, the condensate density and the critical temperature are the same as in the
system without the electric interaction. At the same time, the chemical potential is shifted by
$Cn_q$, and the pressure, the free energy density and the energy density are shifted by
$Cn_q^2/2$.

The electric interaction constant was estimated as the Coulomb energy of a unit test charge at
the center of a uniformly charged sphere, $C=2\pi e^2 R^2$, which gives
$C\approx326\MeVfmc$ for $R=6\fm$. For the charge densities $0.05$ and $0.10\fmc$ the shift of the
chemical potential is about $16$ and $33\MeV$. At low temperatures it is larger than the
contribution of the strong mean field, so the electric interaction cannot be regarded as a small
correction.

The heat capacity at a fixed charge density does not depend on the electric interaction. In the
phase with the condensate it is almost the same for both charge densities, since the density of
thermal $\pi^-$ mesons is determined by the temperature only, while the density of $\pi^+$ mesons
remains low.
At the same time the electric interaction shifts the pressure by the constant $Cn_q^2/2$ and the isothermal bulk modulus by the constant $Cn_q^2$.
Without the electric interaction the bulk modulus is negative in the phase with the condensate,
i.e., the homogeneous system is mechanically unstable because of the attraction in the strong mean
field, and the pressure is negative at low temperatures. For the estimated value of $C$ both the pressure and the isothermal bulk modulus are positive in the whole temperature
interval, so the electric interaction may stabilize the homogeneous pion--antipion system. This improves the model from~\cite{Anchishkin2022PRC} and eliminates the problem of negative pressure at low temperatures.

The proposed formalism is general and can be applied to any two-component system of oppositely
charged bosons, provided that the strong and electric parts of the mean field are specified.
Natural extensions of this work include the dependence of the results on the attraction
parameter $\kappa$ and on the size of the system, taking into account the charge of protons in the
electric mean field, a net charge density that changes during the expansion of the
fireball, finite-size effects~\cite{Zalewski2017} and an external magnetic
field~\cite{Ayala2017}, as well as a comparison with the phase structure at finite isospin chemical
potential~\cite{SonStephanov2001,Andersen2018}.

\begin{acknowledgments}
V.~Karpenko and D.~Zhuravel acknowledge support from the National Academy of Sciences of Ukraine
within the project ``Properties of new types of strongly interacting matter in dynamical and
statistical models of nucleus--nucleus collisions'' (No.~0126U002585). This publication is based
upon work from COST Action CA24139, SCALES (Superfluid Condensates in Astrophysics and Laboratory
Experiments), supported by COST (European Cooperation in Science and Technology).
\end{acknowledgments}

\bibliography{references}

\end{document}